\documentclass[aps,prl,twocolumn,superscriptaddress,amsmath,amssymb,reprint]{revtex4-2}
\usepackage{graphicx}
\graphicspath{{figs/}}
\usepackage{amsmath}
\usepackage{booktabs}

\usepackage{xcolor}
\definecolor{mygreen}{HTML}{0a8154}
\definecolor{myblue}{RGB}{0,91,210}
\definecolor{mybluee}{HTML}{1987b1}
\definecolor{myred}{HTML}{bf0000}
\definecolor{mymaroon}{HTML}{800000}

\usepackage[
colorlinks=true,
linkcolor=red,
citecolor=myblue,
urlcolor=mymaroon,
linkcolor=myred]{hyperref}

\providecommand{\GRoneD}{\texttt{GR1D}}
\usepackage[normalem]{ulem}

\definecolor{poppy}{HTML}{F7F4EB}
\definecolor{ultramarine}{RGB}{247, 244, 235} 
\definecolor{ultramarine2}{cmy}{0, 1, 5, 3}
\definecolor{ritam}{RGB}{30,144,255} 
\definecolor{asim}{RGB}{60,179,113} 
\definecolor{shamim2}{RGB}{36,135,33} 
\definecolor{shamim}{RGB}{255,99,71} 
\definecolor{correction}{RGB}{0,115,207}
\definecolor{correctionn}{RGB}{204, 54, 139}

\usepackage{orcidlink}

\begin{document}


\title{Dark matter thermodynamics governs accretion-induced collapse of neutron stars}

\author{Asim Kumar Saha \orcidlink{0009-0000-8375-4833}}
\email{asim21@iiserb.ac.in}
\affiliation{Indian Institute of Science Education and Research Bhopal, Bhopal 462066, India}

\author{Shamim Haque \orcidlink{0000-0001-9335-5713}}
\affiliation{Indian Institute of Astrophysics, Block 2, 100 Feet Road, Koramangala, Bengaluru 560034, India}

\author{Ritam Mallick \orcidlink{0000-0003-2943-6388}}
\email{mallick@iiserb.ac.in}
\affiliation{Indian Institute of Science Education and Research Bhopal, Bhopal 462066, India}

\begin{abstract}

Can dark matter accretion dynamically collapse a stable neutron star? Using general-relativistic two-fluid hydrodynamics, we systematically study such dynamical scenarios for the first time. We find that cold accreting dark matter of $\sim 1\%$ of the stellar mass causes stable heavy-mass neutron stars to collapse into black holes. Interestingly, moderate thermal pressure feedback from the shocks in the accreting dark matter prevents collapse; however, the thermal pressure in nuclear matter does not affect the outcome. The resulting low-mass transmuted black holes could cluster near the maximum neutron star mass.


\end{abstract}

\maketitle

\emph{Introduction.}---Neutron stars (NSs) can capture dark matter (DM) over their lifetime, or form in environments rich in it~\cite{Goldman1989,deLavallaz2010,Kouvaris2012,Guver2012,Bramante2014,Baryakhtar2017}, which makes them probes of a DM sector that laboratory searches have not yet found~\cite{Bertone2018}. If the DM interacts with ordinary matter only through gravity, the star is a two-fluid object: a nuclear matter fluid (NM) and a DM fluid, each with its own equation of state (EOS) but sourcing one metric~\cite{Ivanytskyi2019,Das2020,Giangrandi2022}. DM-induced collapse underlies NS bounds on asymmetric DM~\cite{KouvarisTinyakov2011,Kouvaris2012,Bramante2014} and has been proposed as a source of black holes (BHs) below the NS maximum mass~\cite{Takhistov2021,Dasgupta2021}. Such arguments compare the accreting star with the equilibrium stability limit. Yet strong perturbations can drive a stable NS to collapse~\cite{Novak2001,Noble2016,Borthakur2026}, and accretion can certainly be a triggering source of such non-linear perturbations. We therefore ask: can accreting DM dynamically collapse an NS to BH, especially a stellar configuration that was otherwise stable under linear perturbations?

We systematically attempt this interesting scenario by performing a campaign of simulations using general-relativistic two-fluid simulations of a NS accreting a DM cloud. With a cold EOS, accreting DM as heavy as $\sim 1\%$ of the compact object triggers the collapse of the stable heavy-mass NSs to BHs. Therefore, the collapse threshold for NSs lies below the turning-point criterion for dynamical stability and depends on the characteristics of the accreting DM cloud. Because the two-fluid TOV of this stellar model, that is, an NS with accumulated DM at the core, suggested a stable equilibrium solution, we conclude that the accretion phenomenon is fully responsible for nonlinearly perturbing the star, favouring a collapse to a BH. The outcome is decided by the mass of the DM cloud, the velocities at which it approaches the star and, interestingly, the thermodynamics of the DM. If the DM fluid is allowed to accommodate thermal pressure feedback using the shocks arising from the accretion dynamics, application of a moderate thermal component prevents the collapsing scenario.


\begin{figure}[b]
\centering
\includegraphics[scale = 0.9]{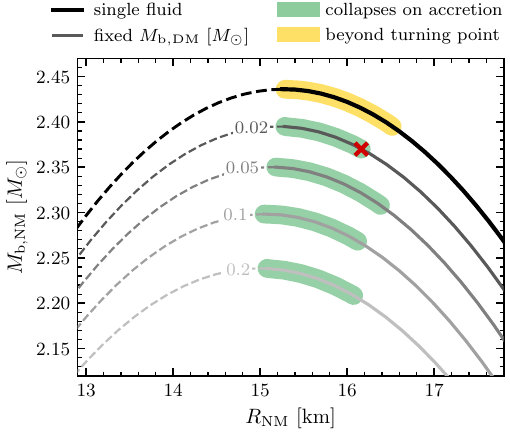}
\caption{Baryonic mass ($M_\mathrm{b,NM}$) versus radius ($R_\mathrm{NM}$) of nuclear matter (NM) for various amounts of dark matter (DM). Black refers to the case without DM, while progressively lighter shades of grey have increasing amounts of DM, indicated by the respective values of $M_{\rm b,DM}$ in $M_\odot$. Solid lines mark the stable TOV solutions and dashed lines the unstable ones. The yellow band marks stars that have no stable equilibrium with $0.02\,M_\odot$ of DM. The green bands mark stars that have a stable equilibrium with the DM included, but collapse when accreted. The red cross is the reference stellar configuration $M_\mathrm{b,NM}=2.3700\,M_\odot$, evolved in fig.~\ref{fig:acc0}.}
\label{fig:acc}
\end{figure}

\emph{Two-fluid stars.}---Each fluid $i\in\{{\rm NM},{\rm DM}\}$ is a perfect fluid with conserved rest-mass current and stress--energy, interacting with the other only through gravity. Our reference EOSs are polytropes $P_i=K_i\rho_i^{\Gamma_i}$ with $\Gamma_{\rm NM}=2$, $K_{\rm NM}\simeq183.5$ and $\Gamma_{\rm DM}=1.795$, $K_{\rm DM}\simeq731$ (in GU); the corresponding single-NM fluid star has a maximum baryonic mass $M_\mathrm{b,TOV}=2.4361\,M_\odot$. For a single-fluid star, the onset of radial instability is identified by the maximum of the mass ($M_{\rm TOV}$), where the fundamental radial mode reaches zero frequency \cite{Chandrasekhar1964,Bardeen_1966,Sorkin1982,Friedman1988}. In a two-fluid system, the presence of two independently conserved baryonic masses, $M_{\rm b,NM}$ and $M_{\rm b,DM}$, modifies the stability criterion: a zero-frequency mode appears when $\det\partial(M_{\rm b,NM},M_{\rm b,DM})/\partial(\rho_{c,\rm NM},\rho_{c,\rm DM})$ vanishes \cite{Henriques1990,Leung2012,Kain2021,Hippert2023,Chen2025,Caballero2024,Kumar_A_2025}, beyond which static configurations are unstable and susceptible to collapse \cite{Gleason2022}. Along a sequence of constant $M_{\rm b,DM}$, corresponding to stars after their DM content has been accreted, this stability limit coincides with the resultant two-fluid $M_{\rm TOV}$. Thus, a configuration below this turning point admits a stable equilibrium with the same amount of DM. Sequences with different \(M_{\rm b,DM}\) is shown in Fig.~\ref{fig:acc}. However, whether accretion drives the star toward that equilibrium remains a question that requires a dynamical point of view.


\emph{Numerical setup.}---We evolve both fluids in conservative form in radial-gauge, polar-slicing coordinates, following GR1D~\cite{O_Connor_2010}, with source terms for two fluids sharing the same underlying metric. The hydrodynamic equations are evolved on a uniform grid of $\Delta r=50$~m, with PPM reconstruction \cite{ColellaWoodward1984} (MC-limited TVD reconstruction \cite{vanLeer1977} in the five innermost cells), HLLE fluxes \cite{Einfeldt1988}, second-order Runge--Kutta time integration and a Courant factor of $0.5$ \cite{ShuOsher1988}. Each fluid is assigned an atmosphere with density value of $1.6\times10^{-15} M_\odot^{-2}$ ($10^{3}~{\rm g/cm^{3}}$). Primitive variables are recovered with a Newton--Raphson iteration on the pressure, to a relative tolerance of $10^{-10}$. The detailed implementation of the code and the convergence tests can be found in \cite{CompanionPRD}.

\begin{figure}
\centering
\includegraphics[scale = 0.9]{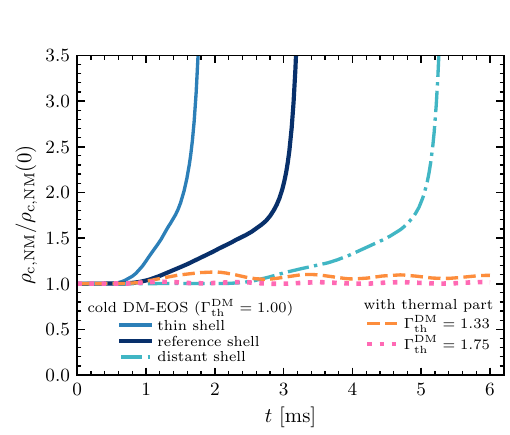}
\caption{Normalised central NM density ($\rho_\mathrm{c,NM}$), for the $M_\mathrm{b,NM}=2.3700\,M_\odot$ star accreting $M_\mathrm{b,DM}=0.02\,M_\odot$ of DM. Blue curves show the cold DM EOS for the thin ($40$--$50$~km), reference ($40$--$90$~km) and distant ($100$--$150$~km) shells, all of which end in collapse. Orange and pink curves show the reference shell with a thermal part, where the star survives and es stable oscillation.}
\label{fig:acc0}
\end{figure}

\emph{Accretion setup.}---The initial configuration consists of a single-fluid TOV star on the stable branch, surrounded by a DM cloud with $M_{\rm b,DM}=0.02\,M_\odot$. In the reference setup, the DM is initially distributed in a uniform, static shell extending from $40$ to $90$~km. The constant shell density ($\approx 2.27\times10^{-8}\ M_\odot^{-2}$) requires sufficiently strong DM self-interactions to keep the DM collisional. In particular, a mean free path below $50$~km requires $\sigma/m\gg1.4\times10^{-17}\,{\rm cm^2\,g^{-1}}$ at this density. The DM undergoes shocks as the shell converges, while interacting with the NM only through gravity. For constant $M_{\rm b,DM}=0.02\,M_\odot$, the turning point of the two-fluid equilibrium sequence occurs at $M_{\rm b,NM}=2.3951\,M_\odot$ (a difference of $\Delta M_\mathrm{b}:= 0.0410 M_\odot$ from $M_\mathrm{b,TOV}$). Thus, all stars that evolved below this threshold admit a stable two-fluid equilibrium configuration towards which the system can settle, as shown in Fig.~\ref{fig:acc}.

\begin{figure}
\centering
\includegraphics[scale = 0.9]{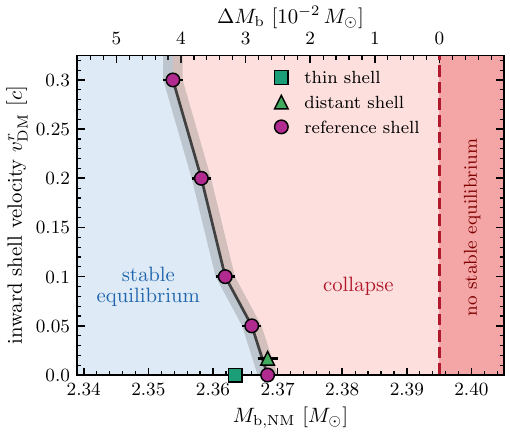}
\caption{Collapse threshold for the accretion with $M_{\rm b,\rm DM}=0.02\,M_\odot$ of cold DM, as a function of the inward shell velocity. Circles: reference shell ($40$--$90$~km), released at rest or moving inward at $0.05$--$0.3c$. Square and triangle corresponds to thin ($40$--$50$~km) and distant ($100$--$150$~km) shells respectively, both released from rest; the triangle is offset vertically for clarity. The grey band marks the boundary separating the collapse (pink shade) and stable equilibrium (blue shade) regions. The dashed vertical line marks the turning point of the constant $M_{\rm b,DM}$ sequence, $M_{\rm b,TOV}=2.395\,M_\odot$, beyond which no stable equilibrium exists (dark red). The top scale gives the collapse threshold below the turning point, $\Delta M_\mathrm{b}=M_{\rm b,TOV}-M_{\rm b,\rm NM}$.}
\label{fig:3}
\end{figure}


\emph{Accretion induced collapse.}---With a cold DM EOS, stars with $M_{\rm b,NM}\geq2.3700\,M_\odot$ collapses on accreting DM of $M_\mathrm{b,DM}=0.02\,M_\odot$. The central density $\rho_{\rm c,NM}$ exponentially rises to more than three times its initial value (fig.~\ref{fig:acc0}), while the central lapse $\alpha_{\rm c}$ falls below $0.05$ (see fig.~\ref{fig:lapse_evolution} of the supplemental material). We take this as BH formation, since polar slicing cannot follow the evolution up to a horizon. A star just below this threshold, $2.3669\,M_\odot$, remains stable, although its $\rho_{\rm c,NM}$ rises by $46\%$, indicating only compactification of the star due to accretion. Between $2.3700\,M_\odot$ and the corresponding two-fluid $M_{\rm TOV}$, stable equilibrium exists, but the stars collapse instead of settling into it (see stellar models highlighted with green segments in fig.~\ref{fig:acc}). For larger DM masses, $M_{\rm TOV}$ moves lower, reaching $2.238\,M_\odot$ for $M_{\rm b,DM}=0.2\,M_\odot$. For the same $M_{\rm b, NM}$, there are both a stable and an unstable equilibrium, with gravitational masses $M_\mathrm{s}$ and $M_\mathrm{u}$, respectively. Their difference ($M_\mathrm{u}-M_\mathrm{s}=6.0\times10^{-4}\,M_\odot$) acts as a barrier, which is about ten times smaller than the gravitational energy released by the infall ($5.7\times10^{-3}\,M_\odot$). The infall can thus carry the star past the unstable configuration.

\begin{figure}
\centering
\includegraphics[scale = 0.9]{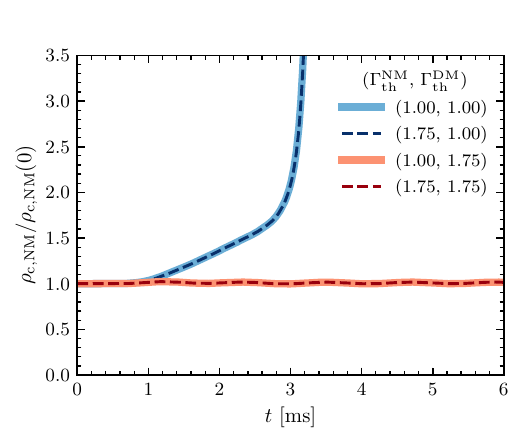}
\caption{
Normalized central density evolution of the $M_\mathrm{b,NM}=2.3700\,M_\odot$ star accreting the $M_\mathrm{b,DM}=0.02\,M_\odot$ reference shell, for different $(\Gamma_{\rm th}^{\rm NM},\Gamma_{\rm th}^{\rm DM})$.}
\label{fig:4}
\end{figure}


Figure~\ref{fig:3} shows how the collapse threshold depends on the DM shell properties. For the reference shell released at rest, the threshold lies at $\sim2.3700\,M_\odot$. Giving this shell an inward velocity $v^\mathrm{r}_{\rm DM}=\alpha^{-1}dr/dt$, lowers the threshold steadily to $\sim2.3634\,M_\odot$ at $0.1c$ and $\sim2.3553\,M_\odot$ at $0.3c$. The initial position of the shell matters too, extending beyond the trivial energy release during accretion. A thin shell between $40$ and $50$ km releases the least, $5.2\times10^{-3}\,M_\odot$, yet lowers the threshold to $2.3600$--$2.3669\,M_\odot$, whereas a distant shell between $100$ and $150$~km releases the most, $6.1\times10^{-3}\,M_\odot$, but has the same threshold as the reference shell. For every cold shell cases considered here, the threshold lies $0.025$--$0.043\,M_\odot$ below the two-fluid $M_{\rm b,TOV}$.



\emph{Effects of thermal part.}---The cold EOS, however, hides the step that matters. The infalling DM is shocked as it converges on itself near the stellar surface, and with a cold EOS the internal energy it gains adds to the gravitating mass but not to the pressure. We therefore add a thermal component via $P_i=K_i\rho_i^{\Gamma_i}+(\Gamma_{\rm th}-1)\rho_i(\epsilon_i-\epsilon_{i,\rm cold})$ to both fluids (see Supplemental Material for more discussion). Applying it to one fluid at a time shows that only the DM thermal part matters. A thermal NM with cold DM collapses exactly as the cold evolution, because the DM passes through the star without shocking the NM and barely adds to the NM thermal pressure. In contrast, a cold NM with thermal DM significantly impacts the outcome of dynamical evolution. Hence, the outcome is decided by the thermal part of the DM, with little influence from the NM, as shown in fig.~\ref{fig:4}. With $\Gamma_{\rm th}^{\rm DM}=1.0$ (cold) the star collapses irrespective of $\Gamma^\mathrm{NM}_\mathrm{th}\in[1,2]$, whereas $\Gamma_{\rm th}^{\rm DM}=1.75$ halts the collapse in both cases. This holds for the different EOS used in the study; see the supplemental material. In each case, a star $0.025\,M_\odot$ below the respective turning point collapses with cold DM and settles with thermal DM. In the cold evolution, the DM sinks through the NM surface into a dense core, and the NM core collapses at $\sim 3.3$~ms. In the thermal evolution ($\Gamma_{\rm th}^{\rm DM}=1.75$), the DM instead rapidly gains thermal pressure after the first shock at the core and rebounds into an extended envelope, with at most $5.4\%$ of it ever reaching within $10$~km, which limits the perturbation strength on the star (see fig.~\ref{fig:spacetime} of the supplemental material). With $\Gamma_{\rm th}^{\rm DM}=1.75$ none of the stellar model collapses, up to $M_{\rm b,NM}=2.41\,M_\odot$ ($\sim1\%$ lighter than cold $M_{\rm b,TOV}$). Interestingly, for $M_{\rm b, NM}=2.3700\,M_\odot$ star, $9\%$ of the DM is ejected within $30$~ms, and the central NM density never rises by more than $3\%$. $\Gamma_{\rm th}^{\rm DM}=1.33$ also prevents the collapse, with ejecta carrying $8\%$ of the DM and a peak density rise of $13\%$ (see figs.~\ref{fig:long} and \ref{fig:thermal} in supplemental material).

\begin{figure}[h]
\centering
\includegraphics[width=0.92\linewidth]{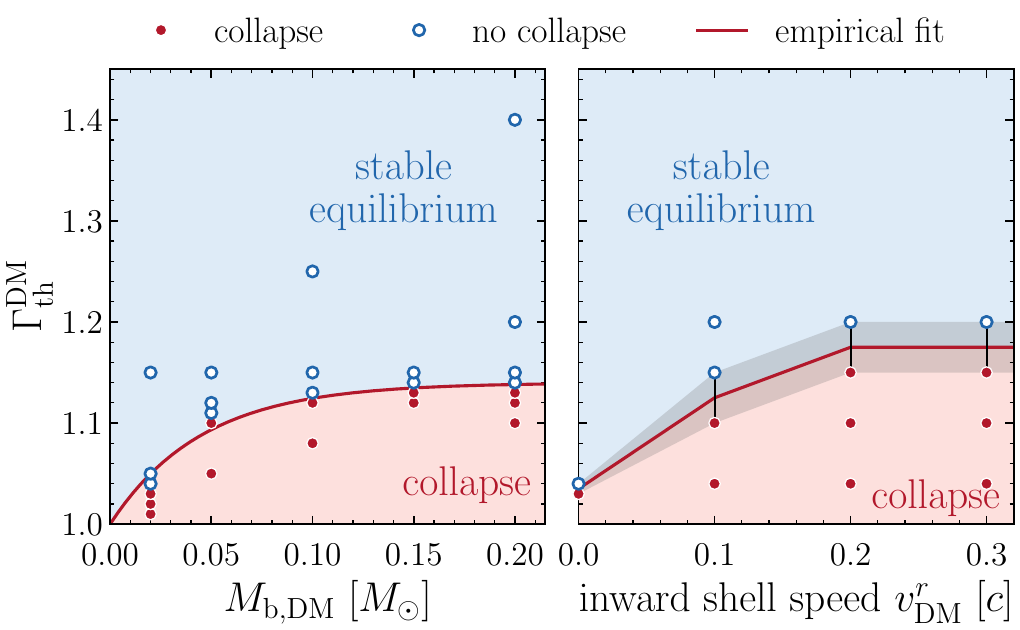}
\caption{\emph{Left:} Critical thermal index as a function of the DM mass $M_{\rm b,DM}$, for shells released at rest onto stars $0.03\,M_\odot$ below their two-fluid $M_{\rm TOV}$. The red line denotes the empirical fit. \emph{Right:} Critical thermal index as a function of the inward shell speed $v^\mathrm{r}_{\rm DM}$, for the $2.3700\,M_\odot$ star and $M_{\rm b,DM}=0.02\,M_\odot$. Here, the red line joins the midpoints of the intervals that bracket the critical value. Filled (open) circles mark runs that collapse (do not collapse).
}
\label{fig:gth}
\end{figure}

How much thermal support is needed? The cold EOS is recovered as $\Gamma_{\rm th}^{\rm DM}\to1$. For the $2.3700\,M_\odot$ star, accreting the $0.02\,M_\odot$ reference shell, the collapse persists up to $\Gamma_{\rm th}^{\rm DM}=1.03$, but the collapse times are progressively delayed as $\Gamma_{\rm th}^{\rm DM}$ increases. For $\Gamma_{\rm th}^{\rm DM}\geq1.04$, the star survives. For clouds of $0.05$, $0.1$ and $0.2\,M_\odot$, each falling onto a star $\lesssim 1.25\%$ below its own turning point, the critical value are $\sim 1.11$, $1.13$, and $1.14$ respectively. Figure~\ref{fig:gth} (left) shows that the critical values of $\Gamma^\mathrm{DM}_\mathrm{th}$ rises with the accreted mass and saturates at 1.14, which is extracted empirically using $\Gamma_{\rm th}^{\rm DM,crit}\simeq1+a[1-\exp(-M_{\rm b,DM}/M_0)]$ with $a=0.140\pm0.009$ and $M_0=0.045\pm0.010\,M_\odot$ (errors scaled by $\sqrt{\chi^2/{\rm dof}}=2.2$). Near the threshold, the collapse sets in late ($5.2$~ms at $1.13$ for $0.15$--$0.2\,M_\odot$), consistent with a lifetime that grows logarithmically towards the critical index, with growth rates of $1.8$--$2.2\,{\rm ms^{-1}}$ comparable to those of the turning-point instability. Figure~\ref{fig:gth} (right) shows that faster delivery raises the required thermal support. For the $2.3700\,M_\odot$ star with thermal DM and cold NM, the critical index is $\sim1.04$ for a shell released from rest ($v_\mathrm{DM}^\mathrm{r}=0.0$). The critical index subsequently increases at $v_\mathrm{DM}^\mathrm{r}=0.1c$, $0.2c$ and $0.3c$. For non-collapsing cases, up to $26\%$ of the DM was found to be ejected from the system (faster infall ejected more of the heated DM). A heavier cloud brings more mass into the core, but it also produces a stronger shock and therefore more heating. As a result, the critical $\Gamma_{\rm th}^{\rm DM}$ rises with the shell mass and finally saturates, as the extra heating increasingly balances the extra mass.

\emph{Observational impact.}---Accreted DM converts only NSs in a narrow band below the maximum mass $M_{\rm TOV}$: for DD2 EOS and cold DM it is $0.05\,M_\odot$ wide in gravitational mass for $0.02\,M_\odot$ of DM and $0.23\,M_\odot$ for $0.2\,M_\odot$. With the high-mass component of the observed NS mass distribution~\cite{Antoniadis2013,Antoniadis2016}, $0.03$--$1.6\%$ of those stars are susceptible, conditional on their encountering such a cloud, whose formation rate is unknown. Taking the black-hole mass as the NS mass plus the accreted DM, an upper estimate, the black holes lie between $2.36$ and $2.61\,M_\odot$. They form a narrow spike near $M_{\rm TOV}$ rather than a copy of the NS mass distribution~\cite{Takhistov2021}. The heaviest of them reach the lower end of the $2.5$--$4.5,M_\odot$ primary of GW230529~\cite{GW230529}. Thermal support narrows the band; because a thermal star above the cold turning point survived our simulated time, the thermal bands are conditional estimates (Supplemental Material~\ref{sm:bh} and fig.~\ref{fig:bh}). 


{\emph{Conclusions.}}---A dynamically accreting neutron star that has a stable equilibrium with conserved mass need not reach it. The equilibrium stability limit of two-fluid stars is not the dynamical limit for accretion, and the thermodynamics of the DM decides which of the two applies. Connecting with the observation GW230529, we show that DM microphysics thus decides whether these BHs form and where their masses pile up.

The answer depends on what happens to the energy the DM gains as it falls. If it provides no pressure, as in a cold or barotropic description, a cloud of only $0.02\,M_\odot$ collapses stars $0.025$--$0.043\,M_\odot$ below the turning point, and how fast the cloud arrives sets the exact threshold. If the shocked DM keeps its heat as pressure, it stays hot and extended, part of it is ejected, and no star below the turning point collapses in our runs. The thermal support needed is modest, well below the values commonly used for nuclear matter: for clouds released from rest, $\Gamma^\mathrm{DM,crit}_\mathrm{th}\simeq1.04$ suffices for $0.02\,M_\odot$ of DM and $\Gamma^\mathrm{DM,crit}_\mathrm{th}\simeq1.14$ for up to $0.2\,M_\odot$, for halting the collapse of the star. Likewise, a $0.02\,M_\odot$ shell arriving at up to $0.3c$ needs $\Gamma^\mathrm{DM,crit}_\mathrm{th}\simeq1.20$ for accreted star to have stable evolution. Survival over the simulated interval does not by itself establish long-term stability. The cold EOS is not a cooling model, so our runs constrain the pressure response of the shocked DM rather than a cooling rate; collapse well below the turning point requires that this pressure be lost or never built up, as for DM that radiates its infall energy efficiently. Barotropic two-fluid models are widely used for DM-admixed stars; conclusions about their dynamical collapse depend on this choice.



Our simulations neglect explicit cooling and therefore constrain the dynamical consequences of the pressure response of shocked DM. Although conventional neutron-star cooling operates over timescales considerably longer than the prompt collapse studied here \cite{Pons1998,Burrows1986}, the cooling timescale of the dark sector remains model dependent. Efficient dark-sector cooling could modify the thermal support and subsequent evolution of the accreted matter. Exploring this possibility requires an explicit treatment of dark-sector energy transport and constitutes a natural extension of the present investigation.

Natural extensions are a DM EOS that follows the heating and cooling of the shocked DM through its self-interactions, accretion spread over many dynamical times, and multidimensional simulations with rotation and magnetic fields that follow the collapse to a horizon and its gravitational-wave and electromagnetic signals.

\begin{acknowledgments}
 \emph{Acknowledgments.}---A.K.S and R.M.~thank the Indian Institute of Science Education and Research (IISER) Bhopal for providing all the research and infrastructure facilities. We thank E.~O'Connor and C.~D.~Ott for making \GRoneD\ publicly available. S.H.~is supported by Research Associateship under the Anusandhan National Research Foundation, India, ARG Grant (No.ANRF/ARG/2025/005821/PS). We used Claude Opus~5.5 (Anthropic) to assist with revising
selected portions of the manuscript and debugging the numerical codes. This work used the packages---{\sc Numpy}~\cite{harris_array_2020}, {\sc SciPy}~\cite{virtanen_scipy_2020}, {\sc Matplotlib}~\cite{hunter_matplotlib_2007}, {\sc Seaborn}~\cite{waskom_seaborn_2021} and {\sc Numba}~\cite{lam_numba_2015}
\end{acknowledgments}


\textit{Data and code availability.}---The raw simulation outputs are available from the authors upon reasonable request. The hydrodynamics and perturbation codes used here are also available from the authors upon reasonable request.

\bibliography{refs}

\clearpage
\onecolumngrid
\setcounter{secnumdepth}{2} 
\setcounter{section}{0}
\setcounter{figure}{0}
\setcounter{table}{0}
\setcounter{equation}{0}
\renewcommand{\thesection}{S\arabic{section}}
\renewcommand{\thefigure}{S\arabic{figure}}
\renewcommand{\thetable}{S\arabic{table}}
\renewcommand{\theequation}{S\arabic{equation}}

\begin{center}
  {\Large\bfseries Supplemental Material for ``Dark matter thermodynamics governs accretion-induced collapse of neutron stars''}
\end{center}
\vspace{0.5cm}
\twocolumngrid

This Supplemental Material gives numerical setup of the accretion runs, the tests specific to these runs, the accretion simulations, including the thermal runs, the collapse criterion, critical thermal index (Sec.~\ref{sm:accretion}), and the masses of transmuted black holes (Sec.~\ref{sm:bh}). The evolution equations, the perturbation equations, the general code tests and the stability analysis of the two fluid equilibrium configurations are given in the companion paper~\cite{CompanionPRD}.

\section{Accretion simulations}\label{sm:accretion}
\emph{Initial data.} The accretion runs model a neutron star that gathers DM from its surroundings: initially there is no DM in the star and no velocity anywhere; a DM cloud far outside the star falls onto it under gravity alone and accumulates in it. The NM star is a single-fluid TOV star with $M_{\rm b,NM}$ given in Table~\ref{tab:acc}. The DM cloud is a uniform-density shell with $M_{\rm b,DM}=0.02\,M_\odot$. Its density is fixed so that the conserved rest mass $4\pi\int r^2X\rho_{\rm DM}W_{\rm DM}\,dr$, the integral of the evolved variable $D_{\rm DM}=X\rho_{\rm DM}W_{\rm DM}$, equals $0.02\,M_\odot$, with $X$ computed from the enclosed mass of the star and cloud. For a shell at rest $W_{\rm DM}=1$. Shell speeds are given as the code's inward velocity variable $v^\mathrm{r}_\mathrm{DM}=\alpha^{-1}dr/dt$, so that the speed measured by the Eulerian observer, $(X/\alpha)|dr/dt|$, is $Xv^\mathrm{r}_\mathrm{DM}$, $4$--$9\%$ larger across $40$--$90$~km. The same convention is used in all figures and tables. The reference shell, $40$--$90$~km and at rest, is the setup of the main runs. To test how the threshold depends on the cloud, we also use a thin shell ($40$--$50$~km, at rest), a distant shell ($100$--$150$~km, at rest), and the reference shell given inward speeds $v^\mathrm{r}_\mathrm{DM}=0.05$, $0.1$, $0.2$ and $0.3c$. The DM is collisional in this model: it passes through the NM star, which it interacts with only through gravity, but is shocked when it meets itself at the centre. 

\begin{figure*}[t]
\centering
\includegraphics[scale = 0.9]{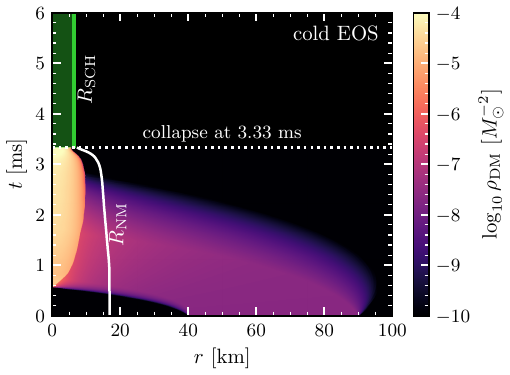}
\includegraphics[scale = 0.9]{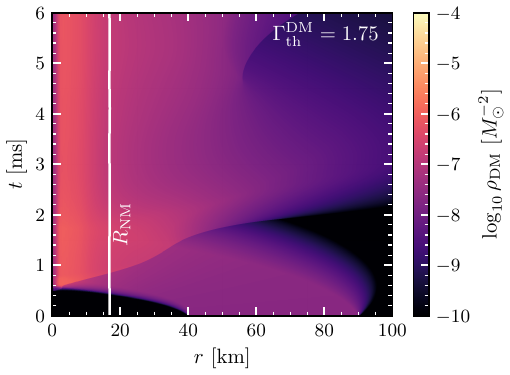}
\includegraphics[scale = 0.9]{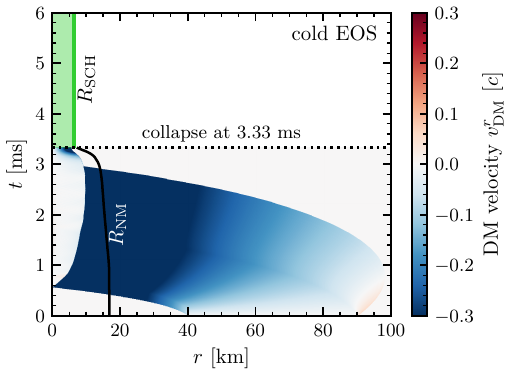}
\includegraphics[scale = 0.9]{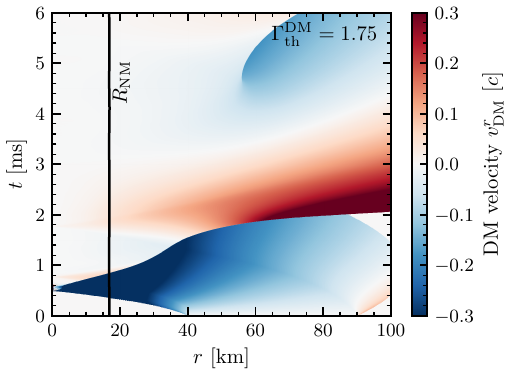}
\caption{Spacetime diagrams of DM accretion onto the star $M_\mathrm{b,NM}=2.3700\,M_\odot$ with the reference shell ($M_{\rm b,DM}=0.02\,M_\odot$ at $40$--$90$~km). The upper panels show the DM rest-mass density and the lower panels the DM radial velocity $v^\mathrm{r}_{\rm DM}$. The left panels are for the cold EOS and the right panels for $\Gamma_{\rm th}^{\rm DM}=1.75$. The solid line marked $R_{\rm NM}$ (white in the upper panels, black in the lower panels) is the NM surface. In the left panels, the dotted horizontal line marks the collapse at $3.33$~ms, and the green shaded region above it lies within the Schwarzschild radius $R_{\rm SCH}=2M$, where $M$ is the total gravitational mass.}
\label{fig:spacetime}
\end{figure*}

\emph{Accretion snapshots.} Figure~\ref{fig:spacetime} follows the $2.3700\,M_\odot$ star with the reference shell, for the cold EOS and for $\Gamma_{\rm th}^{\rm DM}=1.75$. In both cases the shell falls inward and passes freely through the NM surface, since DM and NM interact only through gravity. The DM reaches the center of the star at about $0.5$~ms. For the cold EOS, the thermal pressure needed to counter the infall is absent. The DM piles up at the center and its central density rises to $\sim10^{-5}$--$10^{-4} M_\odot^{-2}$. The NM core is subsequently compressed and finally collapses at $\sim3.3$~ms. With $\Gamma_{\rm th}^{\rm DM}=1.75$, the DM rebounds from the centre and collides with the layers that are still falling in. This forms a shock that heats the DM and travels outward, crossing the NM surface at about $0.8$~ms. Part of the heated DM is ejected with $v^\mathrm{r}_\mathrm{DM}\simeq0.2$--$0.3c$. The rest forms a hot, extended envelope with densities of a few $10^{-7}\,M_\odot^{-2}$ out to tens of km, while the NM central density stays within $3\%$ of its initial value. The DM rest mass within $10$~km shows the difference clearly. In the cold run it reaches $93\%$ of the cloud at $2$~ms and the whole cloud by $3$~ms. With $\Gamma_{\rm th}^{\rm DM}=1.75$ it peaks at only $5.4\%$ ($0.7$~ms) and stays at $3$--$4\%$ thereafter. This lower accumulation of DM at the center limits the compression of the NM core. Table~\ref{tab:acc} summarizes the survey of accretion runs with cold as well as thermal EOS evolutions.

\begin{table*}[t]
\caption{Accretion evolutions. All shells have $M_{\rm b,DM}=0.02\,M_\odot$ and are released from rest. The reference, thin and distant shells extend over $40$--$90$, $40$--$50$ and $100$--$150$~km. In the thermal cases, $\Gamma_{\rm th}$ is applied to both fluids. $t_{\rm coll}$ is the reference time at which the central lapse falls below $0.1$, and collapse means that it falls below $0.05$. $\rho_{c,\rm NM}^{\max}$ is the maximum central NM density relative to its initial value. $\rho_{c,\rm DM}/\rho_{\rm atm}$ is the final central DM density relative to the atmosphere density. "DM frac. on grid" is the DM rest mass on the grid at the end relative to its initial value. $E_{\rm rel}=M_{\rm init}-M_\mathrm{s}$ is the energy released by the infall, and $M_\mathrm{u}-M_\mathrm{s}$ is the energy barrier. Here $M_{\rm init}$ is the initial total gravitational mass, and $M_\mathrm{s}$ and $M_\mathrm{u}$ are the masses of the stable and unstable equilibria with the same baryon masses. Both energies are given in $10^{-3}\,M_\odot$. The evolutions end at $6$~ms, or earlier when the collapsing core can no longer be}
\label{tab:acc}
\footnotesize\setlength{\tabcolsep}{3pt}\begin{tabular}{llcccccccc}
\toprule
Cloud & EOS & $M_{b,\rm NM}$ [$M_\odot$] & Outcome & $t_{\rm coll}$ [ms] & $\rho_{c,\rm NM}^{\max}$ & $\rho_{c,\rm DM}/\rho_{\rm atm}$ & DM frac.~on grid & $E_{\rm rel}$ [$M_\odot$] & $M_\mathrm{u}-M_\mathrm{s}$ [$M_\odot$] \\
\midrule
reference & $\Gamma_{\rm th}=1.33$ & 2.3700 & settles & -- & 1.13 & $1.6\times10^{9}$ & 0.926 & 5.69 & 0.598 \\
reference & $\Gamma_{\rm th}=1.75$ & 2.3700 & settles & -- & 1.02 & $3.1\times10^{7}$ & 0.861 & 5.69 & 0.598 \\
reference & $\Gamma_{\rm th}=1.75$ & 2.3900 & settles & -- & 1.03 & $2.9\times10^{7}$ & 0.859 & 5.96 & 0.054 \\
reference & $\Gamma_{\rm th}=1.75$ & 2.4100 & settles & -- & 1.04 & $3.2\times10^{7}$ & 0.856 & -- & -- \\
distant shell & cold & 2.3669 & settles & -- & 1.49 & $2.8\times10^{10}$ & 1.000 & 6.10 & 0.712 \\
distant shell & cold & 2.3700 & collapse & 5.32 & 5.41 & $1.2\times10^{11}$ & 1.000 & 6.14 & 0.598 \\
reference & cold & 2.3700 & collapse & 3.24 & 5.42 & $1.2\times10^{11}$ & 1.000 & 5.69 & 0.598 \\
thin shell & cold & 2.3500 & settles & -- & 1.43 & $2.4\times10^{10}$ & 1.000 & 5.05 & 1.440 \\
thin shell & cold & 2.3600 & settles & -- & 1.59 & $2.0\times10^{10}$ & 1.000 & 5.14 & 0.988 \\
thin shell & cold & 2.3669 & collapse & 1.93 & 5.50 & $1.2\times10^{11}$ & 1.000 & 5.23 & 0.712 \\
thin shell & cold & 2.3700 & collapse & 1.81 & 5.40 & $1.2\times10^{11}$ & 1.000 & 5.26 & 0.598 \\
\bottomrule
\end{tabular}
\end{table*}


\emph{Shell-speed scan.} We give the reference shell ($40$--$90$~km) an initial inward speed \(v^{\rm r}_{\rm DM}\) of $0.05$, $0.1$, $0.2$ or $0.3c$. In each case we rescale its density so that $M_{\rm b,DM}$ stays fixed at $0.02\,M_\odot$. We keep the cold EOS and find the threshold mass for each shell speed (Fig.~\ref{fig:3} and Table~\ref{tab:vscan}). The threshold decreases steadily as the speed increases. At rest, a star collapses if it is up to $\sim1.1\%$ lighter than the maximum mass of its sequence. For $0.05$, $0.1$, $0.2$ and $0.3c$, this margin grows to $\sim1.2\%$, $1.4\%$, $1.5\%$ and $1.7\%$.

\begin{table}[h]
\caption{Evolutions of the shell-speed scan. In all cases, the reference DM shell ($M_{\rm b,DM}=0.02\,M_\odot$) has an initial inward coordinate speed $v^{r}_{\rm DM}$, and both fluids are cold. The grid spacing is $50$~m. The reference time $t_{\rm coll}$ is when the central lapse first falls below $0.1$, shortly before the collapse at $0.05$. The last column is the peak central NM density relative to its initial value.}
\label{tab:vscan}
\footnotesize
\begin{tabular}{ccccc}
\toprule
$v^\mathrm{r}_\mathrm{DM}~[c]$ & $M_{b,\rm NM}$ [$M_\odot$] & Outcome & $t_{\rm coll}$ [ms] & $\rho_{c,\rm NM}^{\max}$ /$\rho_{c,\rm NM}$ \\
\midrule
0.05 & 2.3615 & settles & -- & 1.44 \\
0.05 & 2.3645 & settles & -- & 1.52 \\
0.05 & 2.3675 & collapse & 2.718 & 5.47 \\
0.10 & 2.3574 & settles & -- & 1.48 \\
0.10 & 2.3604 & settles & -- & 1.55 \\
0.10 & 2.3634 & collapse & 2.574 & 5.55 \\
0.20 & 2.3567 & settles & -- & 1.76 \\
0.20 & 2.3597 & collapse & 2.028 & 5.64 \\
0.20 & 2.3627 & collapse & 1.868 & 5.52 \\
0.30 & 2.3493 & settles & -- & 1.65 \\
0.30 & 2.3523 & settles & -- & 1.85 \\
0.30 & 2.3553 & collapse & 1.847 & 5.76 \\
\bottomrule
\end{tabular}
\end{table}


\emph{Shell speed against thermal support.} A faster-moving shell compresses the star more strongly, but it also produces a greater shock in its DM. We evolve the $2.3700\,M_\odot$ star with the reference shell at $v^{\rm r}_{\rm DM}=0.1c$, $0.2c$ and $0.3c$, keeping the DM rest mass the same. The NM is cold, and the thermal index $\Gamma_{\rm th}^{\rm DM}$ acts only on the DM. We increase it until the star survives (Table~\ref{tab:vgrid}). At rest, applying the index to the DM alone gives the same outcome as applying it to both fluids. The index needed to prevent collapse increases with the shell speed. It is found to be within $1.04$ at rest, $1.15$ at $0.1c$, and $1.20$ at $0.2c$ \& $0.3c$. A faster shell can therefore overcome weak thermal support. With $\Gamma_{\rm th}^{\rm DM}=1.20$ the star survives at every speed, and we expect stiffer values such as $1.33$ and $1.75$ to do the same. Longer runs of the surviving stars show no delayed collapse. The central lapse stays above $\sim0.45$, and the oscillations of the NM core damp out with time.

\begin{table}[h]
\caption{Outcome for different initial inward shell speeds $v^{r}_{\rm DM}$ and DM thermal indices $\Gamma_{\rm th}^{\rm DM}$. In all cases, the $M_{\rm b,NM}=2.3700\,M_\odot$ star accretes the reference DM shell ($M_{\rm b,DM}=0.02\,M_\odot$). The reference time $t_{\rm coll}$ is when the central lapse first falls below $0.1$, shortly before the collapse at $0.05$. The last column is the peak central NM density relative to its initial value.}
\label{tab:vgrid}
\footnotesize
\begin{tabular}{ccccc}
\toprule
$v^\mathrm{r}_\mathrm{DM} [c]$ & $\Gamma_{\rm th}^{\rm DM}$ & Outcome & $t_{\rm coll}$ [ms] & $\rho_{c,\rm NM}^{\max}$/$\rho_{c,\rm NM}^{\max}(0)$ \\
\midrule
0.00 & 1.03 & collapse & 4.115 & 5.42 \\
0.00 & 1.04 & settles & -- & 1.47 \\
0.10 & 1.04 & collapse & 2.171 & 5.41 \\
0.10 & 1.10 & collapse & 2.546 & 5.42 \\
0.10 & 1.15 & settles & -- & 1.46 \\
0.10 & 1.20 & settles & -- & 1.37 \\
0.20 & 1.04 & collapse & 1.731 & 5.42 \\
0.20 & 1.10 & collapse & 1.86 & 5.42 \\
0.20 & 1.15 & collapse & 2.29 & 5.43 \\
0.20 & 1.20 & settles & -- & 1.48 \\
0.30 & 1.04 & collapse & 1.504 & 5.42 \\
0.30 & 1.10 & collapse & 1.603 & 5.42 \\
0.30 & 1.15 & collapse & 1.82 & 5.43 \\
0.30 & 1.20 & settles & -- & 1.53 \\
\bottomrule
\end{tabular}
\end{table}

\emph{A realistic hadronic EOS.} To test whether the outcome depends on the polytropic NM, we repeat the reference case with a seven-segment piecewise-polytropic fit of the DD2 EOS for the NM
, keeping the DM EOS, the reference shell and the grid unchanged. The fit is continuous in pressure and energy density, causal up to the maximum-mass star ($c_\mathrm{s}^2\le0.85$), and reproduces the known $M$--$R$ results of DD2, i.e.~$M_{\rm TOV}=2.412\,M_\odot$ with $R_\mathrm{TOV}=11.81$~km and $R_{1.4}=13.16$~km. With $M_{\rm b,DM}=0.02\,M_\odot$ the turning point lies at $M_{\rm b,NM}=2.8384\,M_\odot$ (corresponding single-fluid $M_{\rm b,TOV}$= $2.8845\,M_\odot$). A star $\sim0.9\%$ lighter ($M_{\rm b,NM}=2.8133\,M_\odot$), similar offset as the reference $2.3700\,M_\odot$ star, collapses with the cold EOS and settles with $\Gamma_{\rm th}^{\rm DM}=1.75$ (Table~\ref{tab:dd2}). The DD2 star is more compact and hence collapses earlier.

\emph{A second DM EOS.} To test how the results depend on the dark sector, we replace the DM polytrope with $\Gamma_{\rm DM}=2$ and $K_{\rm DM}=73.4\,M_\odot^{2}$ (reference: $\Gamma_{\rm DM}=1.795$ and $K_{\rm DM}=731\,M_\odot^{1.59}$). This EOS is softer at the densities reached here. For $M_{\rm b,DM}=0.02\,M_\odot$, the DM forms a compact core of radius $4.2$~km at the maximum mass, compared with $11.6$~km for the reference DM EOS. The maximum mass of this sequence is $M_{\rm b,NM}=2.3819\,M_\odot$. We evolve a $\sim 1\%$ lighter star, with $M_{\rm b,NM}=2.3568\,M_\odot$, together with the reference shell. With cold DM, the star collapses at $2.44$~ms. With $\Gamma_{\rm th}^{\rm DM}=1.75$, it remains stable and its central NM density rises by at most $2.6\%$, while $16\%$ of the DM leaves the grid within our evolution (Table~\ref{tab:dd2}). Thermal support therefore prevents collapse for both DM EOSs, as it does for both NM EOSs.

\begin{table}[h]
\caption{Matched cold and thermal evolutions with the reference DM shell ($M_{\rm b,DM}=0.02\,M_\odot$). Each star is $0.025\,M_\odot$ below the maximum mass of its fixed-$M_{\rm b,DM}$ sequence. The first two pairs compare the DD2 and $\Gamma=2$ NM EOSs with the reference DM EOS. The third pair uses the $\Gamma=2$ NM EOS with a second DM EOS, DM$_2$, which has $\Gamma_{\rm DM}=2$ and $K_{\rm DM}=73.4\,M_\odot^{2}$. In the thermal cases, $\Gamma_{\rm th}^{\rm DM}=1.75$ and the NM is cold. Here $M_{\rm b,NM}$ is given in $M_\odot$, $\alpha_\mathrm{c,0}$ is the initial central lapse, and $\rho_{\rm c,NM}^{\max}$ is the peak central NM density relative to its initial value.}
\label{tab:dd2}
\footnotesize\setlength{\tabcolsep}{3pt}\resizebox{\columnwidth}{!}{\begin{tabular}{lcccccc}
\toprule
NM EOS & $M_{\rm b,NM}$ [$M_\odot$] & DM & Outcome & $t_{\rm coll}$ [ms] & $\alpha_{c,0}$ & $\rho_{c,\rm NM}^{\max}$ \\
\midrule
DD2 & 2.8133 & cold & collapse & 2.10 & 0.378 & 2.51 \\
DD2 & 2.8133 & thermal & settles & -- & 0.378 & 1.02 \\
$\Gamma=2$ & 2.3700 & cold & collapse & 3.24 & 0.545 & 5.42 \\
$\Gamma=2$ & 2.3700 & thermal & settles & -- & 0.545 & 1.02 \\
$\Gamma=2$ & 2.3568 & DM$_2$ cold & collapse & 2.44 & 0.553 & 6.00 \\
$\Gamma=2$ & 2.3568 & DM$_2$ thermal & settles & -- & 0.553 & 1.03 \\
\bottomrule
\end{tabular}}
\end{table}

\begin{figure}[h]
\centering
\includegraphics[scale=0.9]{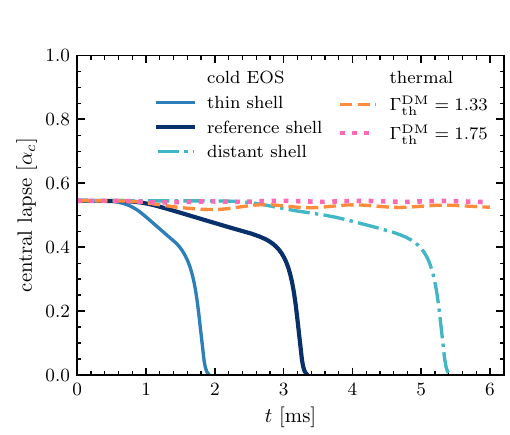}
\caption{Central lapse evolution of the different cases as shown in Fig. \ref{fig:acc0}. 
}
\label{fig:lapse_evolution}
\end{figure}

\emph{Collapse criterion.} Polar slicing cannot penetrate a horizon, and our runs stop once the collapsing core can no longer be evolved. We therefore infer black-hole formation instead of showing it through an apparent horizon. We identify a collapse by two simultaneous signatures, a steep rise in the central density and a fall of the central lapse below $0.05$, as seen in Figs.~\ref{fig:acc0} and \ref{fig:lapse_evolution}. The collapse itself is defined by the central lapse falling below $0.05$. The time $t_{\rm coll}$ quoted in the tables is only a reference time, taken when the central lapse first falls below $0.1$, about $0.03$~ms earlier.

\begin{figure}
\centering
\includegraphics[scale=0.9]{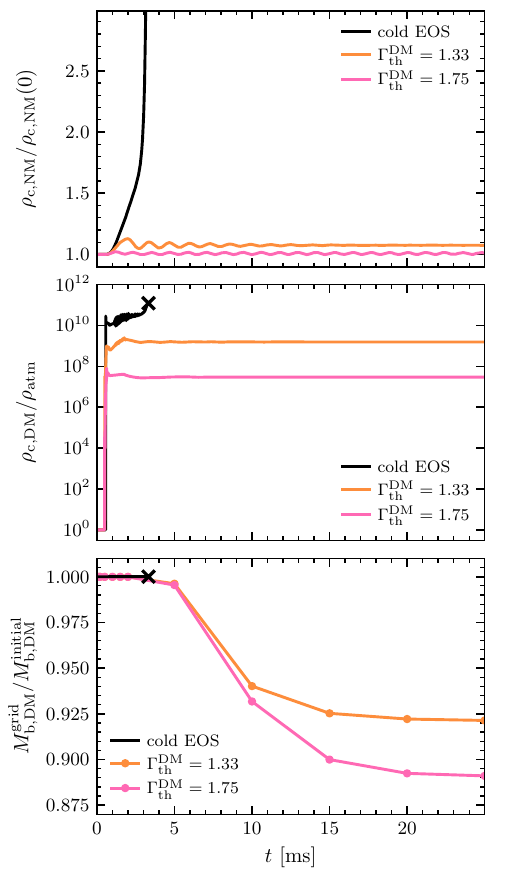}
\caption{ Evolution of the star $M_\mathrm{b,NM}=2.3700\,M_\odot$ accreting the reference DM shell, for the cold EOS (black) and for $\Gamma_{\rm th}^{\rm DM}=1.33$ (orange) and $1.75$ (pink), up to $25$~ms. Top: central NM density relative to its initial value. Middle: central DM density relative to the atmosphere density. Bottom: DM rest mass within our grid relative to its initial value. The crosses mark the end of the cold evolution, at the collapse time of $3.33$~ms.}
\label{fig:thermal}
\end{figure}

\emph{Cold versus thermal.} Fig.~\ref{fig:thermal} compares the three thermal cases for the $2.3700\,M_\odot$ star with the reference shell. In all three, the DM reaches the centre after about $0.55$~ms. With the cold EOS, the central lapse drops from $0.55$ to below $0.05$, and the star collapses at $\sim3.3$~ms. With $\Gamma_{\rm th}^{\rm DM}=1.33$ and $1.75$, the central lapse stays near $0.53$ and $0.54$, and the star remains stable. The central DM density, measured relative to the atmosphere, reaches $\sim10^{11}$ in the cold case. It stays at only $\sim10^{9}$ for $\Gamma_{\rm th}^{\rm DM}=1.33$ and $\sim10^{7}$ for $\Gamma_{\rm th}^{\rm DM}=1.75$. The central NM density follows the same trend. In the cold case, the NM core is strongly compressed until it collapses. For $\Gamma_{\rm th}^{\rm DM}=1.33$ and $1.75$, it oscillates about $1.08$ and $1.01$ times its initial value. In both thermal runs the heated DM expands, and part of it is ejected. By the end of our evolution, about $8\%$ of the DM has moved out of grid for $\Gamma_{\rm th}^{\rm DM}=1.33$, and about $11\%$ for $1.75$.

\begin{figure}
\centering
\includegraphics[scale=0.9]{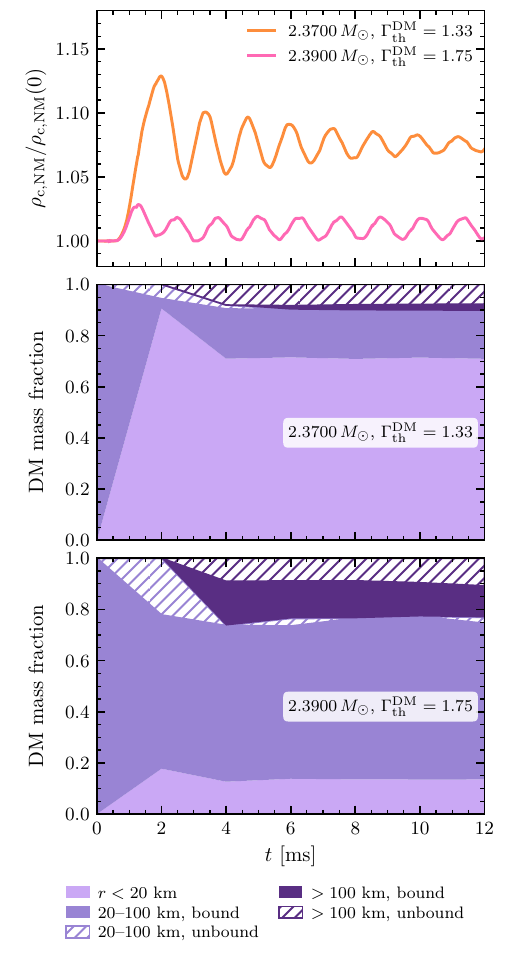}
\caption{Larger-grid evolutions of the star $M_\mathrm{b,NM}=2.3700\,M_\odot$ with $\Gamma_{\rm th}^{\rm DM}=1.33$ and the $2.3900\,M_\odot$ star with $\Gamma_{\rm th}^{\rm DM}=1.75$, both accreting the reference DM shell. Top: central NM density relative to its initial value, for the first (orange) and second (pink) cases. Middle and bottom: distribution of the DM rest mass for the first and second cases, as fractions of its initial value. Colours mark the regions $r<20$~km (light purple), $20$--$100$~km (medium purple) and $r>100$~km (dark purple). Solid bands are bound and hatched bands are unbound ($h\alpha W>1$ with outward velocity). DM that has left the grid is counted as unbound beyond $100$~km.}
\label{fig:long}
\end{figure}

\emph{Larger grid and longer runs.} To find out where the DM goes, we rerun two thermal cases on a larger grid of $400$~km for $12$~ms (Fig.~\ref{fig:long}). The first is the $2.3700\,M_\odot$ star with $\Gamma_{\rm th}^{\rm DM}=1.33$, which keeps the most DM in the core. The second is the $2.3900\,M_\odot$ star with $\Gamma_{\rm th}^{\rm DM}=1.75$, which is the closest to the maximum mass, only $0.005\,M_\odot$ below it. Both stars remain stable throughout. The central lapse never falls below $0.51$ and $0.52$, respectively. The central NM density oscillates about $1.07$ and $1.01$ times its initial value (top panel). The middle and bottom panels show where the DM is found. We divide it into three regions, within $20$~km, between $20$ and $100$~km, and beyond $100$~km. A fluid element is marked as unbound if it moves outward with $h\alpha W>1$ (Bernoulli criterion). The DM that has left the grid is counted as unbound beyond $100$~km. When the infalling DM bounces at the centre, it launches an outflow that eventually leaves the grid. By the end of the evolution, about $8\%$ of the DM is ejected for $\Gamma_{\rm th}^{\rm DM}=1.33$ and $11\%$ for $1.75$. These values are upper limits, since some bound material may also cross the grid edge. Most of the DM stays bound. For $\Gamma_{\rm th}^{\rm DM}=1.33$, about $71\%$ lies within $20$~km, $19\%$ between $20$ and $100$~km, and only $3\%$ is bound beyond $100$~km. For $\Gamma_{\rm th}^{\rm DM}=1.75$, these fractions are $14\%$, $63\%$ and $12\%$. Thus, with thermal support, a small part of the DM is ejected, while most of it remains in a hot, extended envelope around a stable star.

\emph{Critical thermal index.} Table~\ref{tab:gth} lists all evolutions of this scan. For each DM mass we take a star about $0.03\,M_\odot$ below the maximum mass of its own fixed-$M_{\rm b,DM}$ sequence, with the reference shell geometry. The lightest cloud has a slightly smaller offset of $0.025\,M_\odot$. The maximum masses are $M_{\rm b,NM}=2.3951$, $2.3502$, $2.2984$, $2.2635$ and $2.2385\,M_\odot$ for $M_{\rm b,DM}=0.02$, $0.05$, $0.1$, $0.15$ and $0.2\,M_\odot$. We bisect in steps of $0.01$, and the upper limits of the critical index for these five masses are $1.04$, $1.11$, $1.13$, $1.14$ and $1.14$. Just above the critical value, the star survives after a strong second compression, with peak central densities $1.5$--$1.8$ times the initial value. For the fit quoted in the main text, we apply least squares to the midpoints of the final bisection steps and take half a step ($0.005$) as the $1\sigma$ error. The unscaled fit gives $\chi^2/{\rm dof}=4.9$, with residuals up to $0.015$ at $0.02$ and $0.05\,M_\odot$, so the two-parameter form does not describe the data to within these errors. We therefore scale the errors by $\sqrt{\chi^2/{\rm dof}}=2.2$. Treating the critical value as uniformly distributed within each step would give smaller errors, so the scaled values are the conservative choice. The logarithmic growth of the collapse time, $t_{\rm coll}\simeq{\rm const}-\sigma^{-1}\ln(\Gamma_{\rm th}^{\rm DM,crit}-\Gamma_{\rm th}^{\rm DM})$, fits the collapse times for $0.02$ and $0.05\,M_\odot$ to $0.03$ and $0.06$~ms. Here $\sigma$ varies between $1.6$ and $4.0\,{\rm ms^{-1}}$, depending on where the critical value lies within the step, while the turning-point instability has $2.6$--$3.1,{\rm ms^{-1}}$ (Ref.~\cite{CompanionPRD}). The heavier clouds have too few collapsing cases to test this form. The critical values are determined from $6$~ms evolutions, and they also hold at long times. They depend on the offset from the maximum mass and on the cloud geometry, which we keep fixed here.

\begin{table}[h]
\caption{Evolutions of the critical thermal index scan with the reference DM shell. For each DM mass $M_{\rm b,DM}$, $M_{\rm b,NM}^{\rm max}$ is the maximum NM baryonic mass of its constant $M_{\rm b,DM}$ sequence. The thermal index $\Gamma_{\rm th}$ is applied to both fluids, and $\Gamma_{\rm th}=1.00$ is the cold EOS. The grid spacing is $50$~m. The reference time $t_{\rm coll}$ is when the central lapse first falls below $0.1$, shortly before the collapse at $0.05$. The last column is the peak central NM density relative to its initial value, given for the stable cases only.}
\label{tab:gth}
\footnotesize
\resizebox{\columnwidth}{!}{\begin{tabular}{ccccccc}
\toprule
$M_{\rm DM}$ [$M_\odot$] & $M_{b,\rm NM}$ [$M_\odot$] & $M_{b,\rm NM}^{\rm TP}$ [$M_\odot$] & $\Gamma_{\rm th}$ & Outcome & $t_{\rm coll}$ [ms] & $\rho_{c,\rm NM}^{\max}$ \\
\midrule
0.02 & 2.3700 & 2.3951 & 1.00 (cold) & collapse & 3.24 & -- \\
0.02 & 2.3700 & 2.3951 & 1.01 & collapse & 3.36 & -- \\
0.02 & 2.3700 & 2.3951 & 1.02 & collapse & 3.56 & -- \\
0.02 & 2.3700 & 2.3951 & 1.03 & collapse & 4.12 & -- \\
0.02 & 2.3700 & 2.3951 & 1.04 & settles & -- & 1.47 \\
0.02 & 2.3700 & 2.3951 & 1.05 & settles & -- & 1.44 \\
0.02 & 2.3700 & 2.3951 & 1.15 & settles & -- & 1.27 \\
0.05 & 2.3200 & 2.3502 & 1.00 (cold) & collapse & 2.63 & -- \\
0.05 & 2.3200 & 2.3502 & 1.05 & collapse & 2.86 & -- \\
0.05 & 2.3200 & 2.3502 & 1.10 & collapse & 4.29 & -- \\
0.05 & 2.3200 & 2.3502 & 1.11 & settles & -- & 1.56 \\
0.05 & 2.3200 & 2.3502 & 1.12 & settles & -- & 1.51 \\
0.05 & 2.3200 & 2.3502 & 1.15 & settles & -- & 1.43 \\
0.10 & 2.2684 & 2.2984 & 1.08 & collapse & 2.76 & -- \\
0.10 & 2.2684 & 2.2984 & 1.12 & collapse & 3.61 & -- \\
0.10 & 2.2684 & 2.2984 & 1.13 & settles & -- & 1.68 \\
0.10 & 2.2684 & 2.2984 & 1.15 & settles & -- & 1.56 \\
0.10 & 2.2684 & 2.2984 & 1.25 & settles & -- & 1.37 \\
0.15 & 2.2335 & 2.2635 & 1.12 & collapse & 3.74 & -- \\
0.15 & 2.2335 & 2.2635 & 1.13 & collapse & 5.24 & -- \\
0.15 & 2.2335 & 2.2635 & 1.14 & settles & -- & 1.72 \\
0.15 & 2.2335 & 2.2635 & 1.15 & settles & -- & 1.65 \\
0.20 & 2.2085 & 2.2385 & 1.10 & collapse & 2.86 & -- \\
0.20 & 2.2085 & 2.2385 & 1.12 & collapse & 4.23 & -- \\
0.20 & 2.2085 & 2.2385 & 1.13 & collapse & 5.19 & -- \\
0.20 & 2.2085 & 2.2385 & 1.14 & settles & -- & 1.80 \\
0.20 & 2.2085 & 2.2385 & 1.15 & settles & -- & 1.72 \\
0.20 & 2.2085 & 2.2385 & 1.20 & settles & -- & 1.60 \\
0.20 & 2.2085 & 2.2385 & 1.40 & settles & -- & 1.30 \\
\bottomrule
\end{tabular}}
\end{table}

\begin{figure*}[t]
\centering
\includegraphics[scale=0.9]{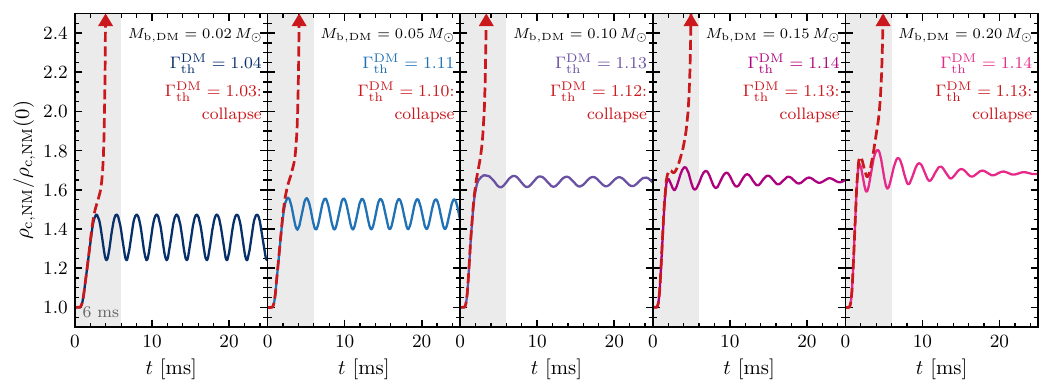}
\caption{Central NM density, relative to its initial value, for $M_{\rm b,DM}=0.02$, $0.05$, $0.1$, $0.15$ and $0.2\,M_\odot$ (left to right). The corresponding stars have $M_{\rm b,NM}=2.3700$, $2.3200$, $2.2684$, $2.2335$ and $2.2085\,M_\odot$. In each panel, the solid line shows the surviving case just above the critical value of $\Gamma_{\rm th}^{\rm DM}$, evolved to $25$~ms. The red dashed line shows the collapsing case, with $\Gamma_{\rm th}^{\rm DM}$ lower by $0.01$, in which the central lapse falls below $0.01$. The grey band marks the first $6$~ms, used to determine the critical values.}
\label{fig:long25}
\end{figure*}

\emph{Long evolutions at the threshold.} To test whether the critical values hold at long times, we consider $\Gamma_{\rm th}^{\rm DM}=1.03$, $1.10$, $1.12$, $1.13$ and $1.13$ for $M_{\rm b,DM}$ ranging $0.02$--$0.2~M_\odot$, the lower values that bracket the critical index (Fig.~\ref{fig:long25}). All of these collapse (dashed lines). A step of $0.01$ higher the star survives, and we extend these cases on the same grid (solid lines). None of them collapses at long times. The central lapse stays above $0.457$, and the central NM density oscillates about a mean value that does not drift. This mean changes by less than $1\%$ of the initial density at late times. The oscillations damp out for $M_{\rm b,DM}=0.1$--$0.2,M_\odot$. At least $99.9\%$ of the DM remains on the grid by the end of our simulation. The critical values in Fig.~\ref{fig:gth} of the main text are therefore unchanged by the end of our simulation.

\emph{Summary of configurations.} Table~\ref{tab:robust} summarizes the NM EOSs, DM EOSs, cloud masses and shell speeds that we tested. All cases evolved with cold DM collapse. For $M_{\rm b,DM}=0.1$, $0.15$ and $0.2\,M_\odot$ at rest, the quoted collapse times are instead for the lowest thermal index that we evolved. In every configuration, the star survives once the DM has enough thermal pressure. For the reference EOSs and shells at rest, the upper limit of the critical index rises from $1.04$ to $1.14$ with cloud mass. For the $0.02\,M_\odot$ shell, it rises from $1.04$ at rest to $1.20$ at $0.2c$ and $0.3c$. For DD2 and the second DM EOS, the star survives at $\Gamma_{\rm th}=1.75$. These critical values are determined over a finite time, but they are also expected to hold at long times. For shells at rest, the surviving stars oscillate about a steady central NM density, $1.37$--$1.69$ times its initial value, with no drift towards collapse.

\begin{table}[h]
\caption{Summary of the configurations tested. Each star is a distance $\Delta M_\mathrm{b}$ below the maximum mass of its fixed-$M_{\rm b,DM}$ sequence and accretes a DM shell with inward speed $v^{\rm r}_{\rm DM}$. The NM EOS is either the $\Gamma=2$ polytrope (P) or DD2. The DM EOS is either the reference one (D1) or the polytrope with $\Gamma_{\rm DM}=2$ (D2). $t_{\rm coll}$ is the collapse time with cold DM, except for the entries marked $a$. $\Gamma_{\rm th}^{\rm crit}$ gives the bisection interval of the critical thermal index, applied to both fluids for shells at rest and to the DM alone for moving shells. The entry ``$<1.75$'' means that the star survives at $\Gamma_{\rm th}=1.75$ and the critical value was not bisected.}
\label{tab:robust}
\footnotesize
\setlength{\tabcolsep}{3pt}
\resizebox{\columnwidth}{!}{%
\begin{tabular}{llccccc}
\hline\hline
NM & DM & $M_{\rm b,DM}$ [$M_\odot$] & $v^\mathrm{r}_\mathrm{DM} [c]$ & $\Delta M_\mathrm{b}$ [$M_\odot$] & $t_{\rm coll}$ [ms] & $\Gamma_{\rm th}^{\rm DM,crit}$ \\
\hline
P & D1 & 0.02 & 0 & 0.025 & 3.24 & 1.03--1.04 \\
P & D1 & 0.02 & 0.1 & 0.025 & 2.09 & 1.10--1.15 \\
P & D1 & 0.02 & 0.2 & 0.025 & 1.68 & 1.15--1.20 \\
P & D1 & 0.02 & 0.3 & 0.025 & 1.46 & 1.15--1.20 \\
P & D1 & 0.05 & 0 & 0.030 & 2.63 & 1.10--1.11 \\
P & D1 & 0.10 & 0 & 0.030 & 2.76$^a$ & 1.12--1.13 \\
P & D1 & 0.15 & 0 & 0.030 & 3.74$^a$ & 1.13--1.14 \\
P & D1 & 0.20 & 0 & 0.030 & 2.86$^a$ & 1.13--1.14 \\
DD2 & D1 & 0.02 & 0 & 0.025 & 2.10 & $<1.75$ \\
P & D2 & 0.02 & 0 & 0.025 & 2.44 & $<1.75$ \\
\hline\hline
\end{tabular}%
}
\raggedright\footnotesize $^a$At the lowest index run, $\Gamma^\mathrm{DM}_{\rm th}=1.08$, $1.12$, $1.10$.
\end{table}


\section{Masses of transmuted black holes}\label{sm:bh}

\begin{figure*}
\centering
\includegraphics[width=0.44\linewidth]{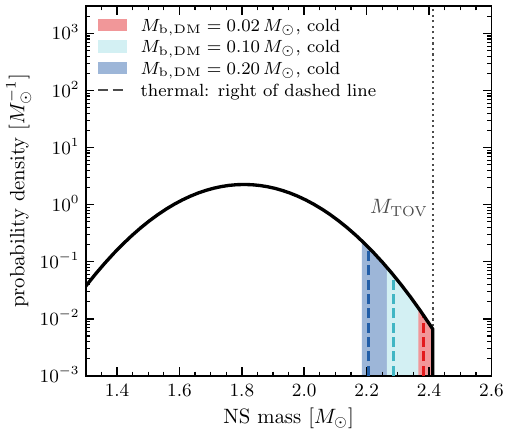}
\includegraphics[width=0.44\linewidth]{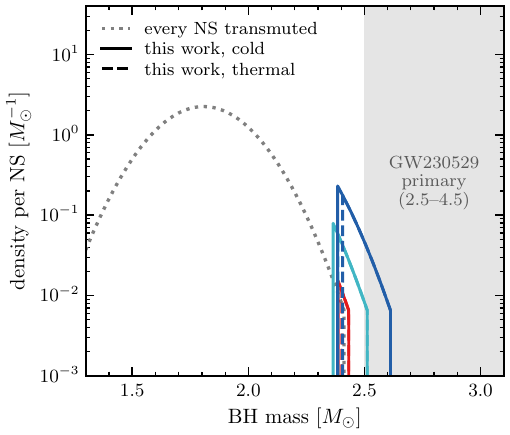}
\caption{{Collapsing NSs and the black holes they form, for the DD2 EOS with $M_{\rm TOV}=2.41\,M_\odot$. Left: the black curve is the assumed NS mass distribution, truncated at $M_{\rm TOV}$ (dotted line). The shaded bands mark the masses that collapse after accreting cold DM, for $M_{\rm b,DM}=0.02$ (red), $0.10$ (teal) and $0.20\,M_\odot$ (blue). In the thermal case, only NSs to the right of the dashed line of the same colour collapse. Right: the resulting black-hole mass distribution for cold (solid) and thermal (dashed) DM, using the same colours. The grey dotted curve shows the case where every NS is transmuted. The grey band marks the primary mass of GW230529 ($2.5$--$4.5,M_\odot$).}}
\label{fig:bh}
\end{figure*}

We turn the collapse thresholds into the masses of NSs that collapse after accreting DM and of the black holes they form, using the DD2 EOS for NM. With cold DM, we take the collapse to extend $0.025\,M_\odot$ below the maximum NM baryonic mass of the fixed-$M_{\rm b,DM}$ sequence for $M_{\rm b,DM}=0.02\,M_\odot$, as found in our DD2 evolution. For $0.05$--$0.2,M_\odot$ we assume an offset of $0.030\,M_\odot$. In the thermal case (thermal index above $\Gamma_{\rm th}^{\rm crit}$), we assume that a star collapses only if it exceeds this maximum mass (Ref.~\cite{CompanionPRD}). We convert these baryonic thresholds to gravitational masses on the single-fluid sequence ($M_{\rm TOV}=2.412\,M_\odot$). We weight them with the high-mass component of the millisecond-pulsar mass distribution, a Gaussian with mean $1.807\,M_\odot$ and width $0.177\,M_\odot$~\cite{Antoniadis2016}, truncated at $M_{\rm TOV}$. The black-hole mass is taken as the NS gravitational mass plus the accreted DM baryonic mass. This is an upper estimate, since it neglects the DM binding energy and any energy or matter that escapes the black hole. Table~\ref{tab:bh} and fig.~\ref{fig:bh} give the results. The collapsing band is $0.03$--$0.23,M_\odot$ wide and contains $0.03$--$1.6\%$ of the high-mass component. This is the fraction of stars susceptible to collapse, not a conversion rate, which would also need the probability that a star meets such a cloud. The black holes lie between $2.36$ and $2.61\,M_\odot$, a narrow range around $M_{\rm TOV}$, rather than the broad NS distribution expected when every NS is transmuted~\cite{Takhistov2021}. The heaviest of them reach the lower end of the $2.5$--$4.5,M_\odot$ primary of GW230529~\cite{GW230529}. Thermal support narrows the band by $0.017$--$0.021,M_\odot$ and lowers the converted fraction by a factor of up to $1.8$. The DM masses considered here far exceed what a NS captures from a smooth galactic halo, so they require a DM-rich environment like the one assumed in our accretion evolutions. For comparison, the softer maximum mass of the $\Gamma=2$ polytrope ($M_{\rm TOV}=2.218\,M_\odot$) gives lighter black holes, $2.18$--$2.42,M_\odot$, and a larger susceptible fraction, $0.6$--$9\%$.

\begin{table}[h]
\caption{Collapsing NSs and the black holes they form, for the DD2 EOS with $M_{\rm TOV}=2.412\,M_\odot$. Here $M_{\rm NS}^{\rm min}$ is the lowest gravitational mass of a NS that collapses, $\Delta M_\mathrm{b}$ is the width of the collapsing band, $f$ is the fraction of the high-mass NS component within this band, and $M_{\rm BH}$ is the range of black-hole masses, taken as the NS gravitational mass plus the accreted DM mass (an upper estimate). The thermal rows assume that only stars above the cold maximum mass of their sequence collapse. All masses are in $M_\odot$.}
\label{tab:bh}
\footnotesize
\begin{tabular}{llcccc}
\toprule
$M_{\rm b,DM}$ [$M_\odot$] & EOS & $M_{\rm NS}^{\rm min}$ [$M_\odot$] & $\Delta M$ [$M_\odot$] & $f$ & $M_{\rm BH}$ [$M_\odot$] \\
\midrule
0.02 & thermal & 2.383 & 0.030 & 0.03\% & 2.40--2.43 \\
0.02 & cold & 2.366 & 0.046 & 0.05\% & 2.39--2.43 \\
0.05 & thermal & 2.342 & 0.070 & 0.09\% & 2.39--2.46 \\
0.05 & cold & 2.322 & 0.090 & 0.15\% & 2.37--2.46 \\
0.10 & thermal & 2.286 & 0.127 & 0.31\% & 2.39--2.51 \\
0.10 & cold & 2.265 & 0.147 & 0.45\% & 2.36--2.51 \\
0.20 & thermal & 2.206 & 0.206 & 1.18\% & 2.41--2.61 \\
0.20 & cold & 2.185 & 0.228 & 1.61\% & 2.38--2.61 \\
\bottomrule
\end{tabular}
\end{table}

\end{document}